\documentclass[11pt,a4paper]{article}
\usepackage[T1]{fontenc}
\usepackage[utf8]{inputenc}
\usepackage{lmodern}
\usepackage{amsmath,amssymb,amsthm,mathtools,mathrsfs}
\usepackage{geometry,enumitem,hyperref,microtype,listings,xcolor}
\hypersetup{colorlinks=true,linkcolor=blue,citecolor=blue,urlcolor=blue}
\numberwithin{equation}{section}
\lstdefinestyle{rankcertificate}{
 language=Python,
 basicstyle=\ttfamily\scriptsize,
 keywordstyle=\color{black}\bfseries,
 commentstyle=\color{black!65},
 numbers=left,
 numberstyle=\tiny,
 numbersep=7pt,
 stepnumber=5,
 xleftmargin=1.3em,
 frame=single,
 framerule=0.3pt,
 columns=fullflexible,
 keepspaces=true,
 showstringspaces=false,
 breaklines=true,
 breakatwhitespace=false,
 tabsize=2,
 captionpos=b
}
\newtheorem{theorem}{Theorem}[section]
\newtheorem{proposition}[theorem]{Proposition}
\newtheorem{corollary}[theorem]{Corollary}

\theoremstyle{definition}\newtheorem{definition}[theorem]{Definition}
\theoremstyle{remark}\newtheorem{remark}[theorem]{Remark}
\newcommand{\Trace}{\operatorname{tr}}
\DeclareMathOperator{\rank}{rank}
\DeclareMathOperator{\grad}{grad}
\DeclareMathOperator{\Exp}{Exp}
\DeclareMathOperator{\Hess}{Hess}

\newcommand{\SM}{\mathcal S}
\newcommand{\IM}{\mathscr I}

\newcommand{\PCM}{\mathrm{PC}}
\newcommand{\Riem}{\mathrm R}
\newcommand{\diff}{\mathrm d}
\newcommand{\address}[1]{\par{\small #1}}
\newcommand{\email}[1]{\par{\small\href{mailto:#1}{\texttt{#1}}}}
\title{Dynamics of Inconsistency and Applications to Pure Shape Dynamics}
\author{Jean-Pierre Magnot}
\date{}
\begin{document}
\maketitle
\begin{center}
\address{SFR MATHSTIC, LAREMA, Universit\'e d'Angers, 2 Bd Lavoisier,
49045 Angers cedex 1, France}
\address{Lyc\'ee Jeanne d'Arc, 40 avenue de Grande Bretagne,
63000 Clermont-Ferrand, France}
\address{Lepage Research Institute, 17 novembra 1, 081 16 Presov, Slovakia}
\medskip
\email{magnot@math.cnrs.fr}
\email{jean-pierr.magnot@ac-clermont.fr}
\end{center}
\vspace{6pt}
\begin{abstract}
We develop a differential-geometric framework for the dynamics of inconsistency indicators associated with group-valued pairwise comparisons. The comparisons are defined by Levi-Civita parallel transport between auxiliary configurations, and their scalar indicators are obtained from triangular holonomies. We derive intrinsic first- and second-variation formulas, formulate projectability criteria for induced dynamics, and distinguish holonomy defects from algebraic correction procedures. For the three-body shape space, we recover the round hemispherical quotient metric and an explicit formula for the variation of triangular holonomy. For four bodies, the gradients of six normalized logarithmic interparticle distances define a local six-object comparison system with twenty triangular indicators. Their leading small-displacement terms are quadratic in the Riemann curvature. In the equal-mass case, a finite-field rank certificate proves that five of these leading indicators give local coordinates on a generic open dense subset; the corresponding full indicators have maximal rank for sufficiently small positive displacement. For arbitrary particle number, we describe the fixed-rank Gram geometry, the metric and gradients needed to construct the comparison system, and the resulting inconsistency-phase geometry under an explicit maximal-rank assumption. Finally, for homogeneous Newtonian four-body dynamics at zero total angular momentum, we transport the pure shape dynamics equations to five independent indicator coordinates, their unit tangent directions, and an additional dimensionless variable. The resulting evolution is local and does not imply a position-only dynamics or monotonicity of inconsistency.
\end{abstract}

\section{Introduction}
Pairwise comparisons provide a natural description of relative information. In the classical scalar setting, a reciprocal comparison matrix is consistent if its coefficients can be represented as ratios of weights. This viewpoint underlies the priority-scaling method of Saaty \cite{Saaty1977} and subsequent investigations of numerical inconsistency, including the indicators of Koczkodaj \cite{Koczkodaj1993} and axiomatic and normalization results \cite{KoczkodajEtAl2017,KoczkodajUrban2018}. Convergence and reduction questions for particular numerical correction algorithms have also been considered \cite{KoczkodajSzarek2010}. A different, geometric perspective arises when comparison coefficients take values in an abstract group. In that setting, the failure of triangular consistency is naturally expressed by a group-valued product, and the corresponding geometry and restricted correction operations were studied in \cite{Magnot2019}. Our aim is to examine the \emph{dynamics} of such defects when the comparison data originate from a smooth geometric configuration space.

Connections and parallel transport furnish an intrinsic realization of group-valued comparisons. Transport along a chosen path between two points yields an isomorphism between tangent spaces; composing the transports around a triangle produces a holonomy element. The resulting defect is gauge covariant, while functions such as its trace in an orthogonal representation are gauge invariant. The relation between curvature and infinitesimal holonomy is classical \cite{AmbroseSinger1953,KobayashiNomizu1963,Lee2018}. Here we use it to construct and differentiate scalar inconsistency observables. In particular, we keep distinct the algebraic notion of correcting a comparison matrix by a specified operation and the geometric task of changing configurations or connections so as to eliminate holonomy. A change of tangent frames alone cannot remove a nontrivial holonomy.

A principal motivation comes from relational mechanics. After eliminating translations, rotations and overall scale, configurations of point particles determine points in a Riemannian \emph{shape space}. The construction of such quotient geometries has an extensive history, from the relational formulation of Barbour and Bertotti \cite{BarbourBertotti1982} to Kendall's theory of shape manifolds and its developments \cite{Kendall1984,KendallEtAl1999}. In mechanics, the geometry of the three-body problem provides a particularly transparent example \cite{Marchal1990,Montgomery2005}. The modern shape-dynamics programme, including its interpretation of intrinsic change and complexity, is developed in \cite{Barbour2012,BarbourKoslowskiMercati2014a,BarbourKoslowskiMercati2014b,Mercati2018}. The pure shape dynamics framework of Koslowski, Naranjo and Vassallo \cite{Koslowski2022} describes motion through the geometry of unparametrized curves in shape space, making it especially appropriate for a study of inconsistency observables and their covariant jets. Related discussions of scale and dynamical similarity appear in \cite{Sloan2018,GrybSloan2021}.

There is, however, an important distinction between \emph{comparing particle distances} and \emph{comparing configurations}. The numerical ratios of any collection of positive interparticle distances form a consistent multiplicative matrix and therefore have no curvature-sensitive inconsistency. We instead use the normalized logarithmic distance functions to define tangent directions on shape space, exponentiate these directions to nearby auxiliary configurations, and compare their tangent spaces by Levi-Civita parallel transport. This prescription requires a small positive displacement parameter. It is local, but it produces genuine holonomy observables from the kinetic shape metric. The quotient description in terms of Gram matrices is closely related to the geometry of fixed-rank positive semidefinite matrices \cite{MassartAbsil2020}, while the Bures--Wasserstein viewpoint provides useful context for the full-rank case \cite{BhatiaJainLim2019}. Standard tools for Riemannian submersions and matrix manifolds underpin several of our computations \cite{ONeill1966,Absil2008}.

Our first results hold on general Riemannian manifolds: we define the comparison holonomies and their gauge-invariant scalar indicators, establish intrinsic variation formulas depending on the covariant two-jets of curves, and give a precise criterion for a dynamics to project to the space of indicators. We then describe the three-body shape space as a round open hemisphere, and use the solid-angle formula \cite{vanOosteromStrackee1983} to obtain a direct expression for triangular holonomy and its second variation. The main finite-dimensional example is the four-body system. Its six positive distance observables yield a six-object geometric comparison system with twenty triangular indicators. In the equal-mass case, an exact rank calculation, reproducible from the complete program in Appendix~\ref{app:certificate-code}, proves maximal generic rank for the leading small-displacement inconsistency map. This supplies local coordinates on the five-dimensional rank-three shape stratum and, for sufficiently small displacements, on the image of the full comparison map. The calculation is deliberately stated with its precise mass and small-displacement hypotheses.

For arbitrary particle number, we construct the fixed-rank Gram stratum, describe its kinetic quotient metric by a Sylvester equation, and compute the gradients of normalized distances. We obtain a conditional realization of the inconsistency-indicator manifold and its cotangent geometry wherever the indicator map has maximal rank. We do \emph{not} claim such rank for every particle number or a global embedding. Finally, we transport the homogeneous pure shape dynamics equations to local inconsistency coordinates for four equal masses under zero-momentum reduction and a fixed admissible branch of the scale-free equations. The indicator values alone do not determine a physical trajectory: directions and an additional dynamical variable are necessary, and no general monotonicity of inconsistency follows from the conservative dynamics.

The article is organized as follows. Section~\ref{sec:pcm} introduces group-valued comparisons and holonomy; Sections~\ref{sec:indicators} and \ref{sec:dynamics} study variations and dynamical reduction. The three-body model is examined in Section~\ref{sec:three}, followed by the four-body construction and the certified rank theorem in Section~\ref{sec:four}. Section~\ref{sec:nbody} develops the $N$-body Gram geometry and its conditional inconsistency-phase realization. Section~\ref{sec:PSD} treats the application to pure shape dynamics, and the complete rank-certification code is included in Appendix~\ref{app:certificate-code}.

\section{Group-valued comparisons, gauge and holonomy}\label{sec:pcm}
% Foundational references on pairwise comparisons, inconsistency and holonomy.
The scalar comparison setting and its consistency measures are classical \cite{Saaty1977,Koczkodaj1993,KoczkodajSzarek2010,KoczkodajUrban2018}; the group-valued and gauge-theoretic viewpoint used here builds on \cite{Magnot2019}. For general holonomy and connections see \cite{AmbroseSinger1953,KobayashiNomizu1963}.

Let $M$ be a smooth connected Riemannian manifold of dimension $d$, and let $U\subset M$ be a geodesically convex open set. Consider $m\geq3$ labeled points $q_1,\ldots,q_m\in U$. For each ordered pair $(i,j)$ let
\begin{equation}\label{eq:Pij}
P_{ij}:T_{q_i}M\longrightarrow T_{q_j}M
\end{equation}
be Levi-Civita parallel transport along the geodesic segment from $q_i$ to $q_j$. Then $P_{ji}=P_{ij}^{-1}$ and $P_{ii}=\operatorname{id}$.

\begin{definition}
The \emph{triangular consistency defect} based at $q_i$ is
\begin{equation}\label{eq:Hijk}
H_{ijk}=P_{ki}P_{jk}P_{ij}\in SO(T_{q_i}M).
\end{equation}
The system is \emph{consistent} when $P_{ik}=P_{jk}P_{ij}$ for all triples. For an orthogonal transport, we define the normalized scalar inconsistency indicator
\begin{equation}\label{eq:indicator}
I_{ijk}=\frac12\|\operatorname{id}-H_{ijk}\|_{\rm HS}^2
=d-\Trace(H_{ijk}).
\end{equation}
\end{definition}
The orientation in the definition of $H_{ijk}$ matters when the holonomy group is non-abelian. The number $I_{ijk}$ is independent of the initial vertex of a cyclically ordered triangle, and of orthonormal frames, because the three based holonomies are conjugate. Moreover $I_{ijk}\geq0$, and $I_{ijk}=0$ if and only if $H_{ijk}=\operatorname{id}$. The latter follows from $\|\operatorname{id}-H\|_{\rm HS}^2=2d-2\Trace H$.

\begin{proposition}[Gauge invariance]
After choosing an orthonormal frame at each $q_i$, the transports are matrices $A_{ij}\in SO(d)$. Under frame changes $g_i\in SO(d)$, one has
\begin{equation}
A'_{ij}=g_j^{-1}A_{ij}g_i,\qquad H'_{ijk}=g_i^{-1}H_{ijk}g_i.
\end{equation}
Consequently the indicators \eqref{eq:indicator} are gauge invariant.
\end{proposition}
\begin{proof} The identities follow by composing changes of domain and range frames. Conjugacy preserves the trace and Hilbert--Schmidt norm.\end{proof}

\begin{proposition}[Local consistency and flatness]
If all geodesic triangular holonomies in $U$ are trivial, then $\Riem^M=0$ on $U$. Conversely, if $\Riem^M=0$ and $U$ is simply connected, all transports between pairs are path independent and the comparison system is consistent.
\end{proposition}
\begin{proof}
Triviality of arbitrarily small triangular holonomies implies that their leading infinitesimal curvature operators vanish for every tangent two-plane, hence $\Riem^M=0$. Conversely a flat linear connection has path-independent parallel transport on a simply connected open set; composing paths therefore gives the comparison identity.
\end{proof}
\begin{remark}
A single finite consistent comparison matrix does not imply flatness. In particular, restricted inconsistency correction in the algebraic sense of \cite{Magnot2019} is not identical to changing orthonormal frames: gauge changes cannot alter the eigenvalues or the trace of a triangular holonomy.
\end{remark}

\section{Differential geometry of inconsistency indicators}\label{sec:indicators}
The distinction between inconsistency indicators, their normalization, and reduction procedures is discussed in \cite{KoczkodajEtAl2017,KoczkodajUrban2018}. Standard geometric variation identities may be found in \cite{Lee2018,KobayashiNomizu1963}.

Let
\begin{equation} \mathcal C_m(U)=\{Q=(q_1,\ldots,q_m)\in U^m: q_i\ne q_j\text{ for }i\ne j\}\end{equation}
(or retain coinciding points when a smooth degenerate comparison is desired). Within a convex set, the transports, holonomies and indicators are smooth functions of $Q$; no choice of matrix frames is required to define $I_{ijk}$. Define
\begin{equation}\label{eq:imap}
\IM: \mathcal C_m(U)\longrightarrow\mathbb R^{\binom m3},\qquad Q\longmapsto (I_{ijk}(Q))_{i<j<k}.
\end{equation}
Equip $U^m$ with the Riemannian product metric $G=g\oplus\cdots\oplus g$.

\begin{theorem}[Intrinsic second variation]\label{thm:second}
Let $Q(t)$ be a $C^2$ curve in $\mathcal C_m(U)$, with $V=\dot Q$ and $B=\nabla^G_VV$. For every triangular inconsistency indicator,
\begin{align}\label{eq:jetvar}
\frac{\diff}{\diff t}I_{ijk}(Q(t))&=\diff I_{ijk}|_Q(V),\\
\frac{\diff^2}{\diff t^2}I_{ijk}(Q(t))&=\Hess^G I_{ijk}|_Q(V,V)+\diff I_{ijk}|_Q(B).
\end{align}
Thus the second variation depends only on the covariant two-jet $(Q,V,B)$.
\end{theorem}
\begin{proof}
The first identity is the chain rule. Differentiating covariantly, the derivative of the one-form $\diff I$ along $V$ is $(\nabla^G_V\diff I)(V)+\diff I(\nabla^G_VV)$, which is the claimed Hessian identity.
\end{proof}
\begin{remark}[Reparametrization]
The second derivative with respect to an arbitrary parameter is not invariant under nonlinear reparametrization. For an oriented regular curve $Q$ we may use its $G$-arc length $s$ and obtain \eqref{eq:jetvar} with $|V|_G=1$. Independent unparametrized trajectories $q_i$ do not by themselves determine a curve $Q$ in $M^m$: a matching rule between their points is additional data.
\end{remark}

\begin{proposition}[Quadratic departure from consistency]\label{prop:departure}
Suppose $Q(0)$ is consistent, so $H_{ijk}(0)=\operatorname{id}$. Then
\begin{equation}\label{eq:departure}
I_{ijk}(0)=I'_{ijk}(0)=0,\qquad
I''_{ijk}(0)=\|\dot H_{ijk}(0)\|_{\rm HS}^2\geq0,
\end{equation}
where $\dot H$ is computed in any smooth orthonormal trivialization at the base point.
\end{proposition}
\begin{proof}
Since $I=\tfrac12\|I-H\|^2$, its first derivative is $-\langle I-H,\dot H\rangle$ and its second derivative at $H=I$ is $\|\dot H\|^2$. The derivative at the identity is unchanged up to conjugacy by the chosen frame.
\end{proof}
This proposition highlights why $\diff I=0$ on the consistent locus cannot be used as an infinitesimal tangency test. The linearized holonomy, not merely the first derivative of its squared norm, is the appropriate constraint.

\section{Dynamics of inconsistency and reduction}\label{sec:dynamics}
Let $X$ be a smooth vector field on a manifold $Z$ of geometric configurations and let $F:Z\to\mathbb R^r$ be a smooth family of inconsistency observables (for example $F=\IM$). Write $Y=F(Z)$, with its local smooth structure wherever $F$ has constant rank.

\begin{theorem}[Projectability criterion]\label{thm:project}
Suppose $F:Z\to Y$ is a surjective submersion with connected or disconnected fibres and $Y$ is an embedded manifold. There exists a unique smooth vector field $\overline X$ on $Y$ such that
\begin{equation}\label{eq:project}
\diff F_z(X_z)=\overline X_{F(z)}\qquad(z\in Z)
\end{equation}
if and only if $\diff F(X)$ is constant on each fibre of $F$.
\end{theorem}
\begin{proof}
Necessity is immediate. For sufficiency set $\overline X_y=\diff F_z(X_z)$ for any $z\in F^{-1}(y)$. The fibre condition makes this well defined. By local smooth sections of a submersion it is smooth. Uniqueness follows from surjectivity.
\end{proof}
\begin{corollary}[Local full-rank reduction]\label{cor:rank}
If $F$ has rank $\dim Z$ at $z_0$, then, after restricting to a neighborhood $W$ of $z_0$, it is an embedding into its image. Every vector field $X$ on $W$ therefore induces a unique local vector field on $F(W)$.
\end{corollary}
\begin{proof}
Apply the constant rank theorem and shrink $W$ so that $F|_W$ is an embedding. Push forward the vector field by its inverse on $F(W)$.
\end{proof}
\begin{remark}
For a prescribed $F$ with rank smaller than $\dim Z$, projectability is a substantive restriction. The generic maximal-rank theorem for the four-body equal-mass model is proved in Theorem~\ref{thm:maxrank}. No corresponding general statement is asserted for arbitrary masses or particle numbers.
\end{remark}

The second-order case has a similar exact formulation. Let $\nabla^Z$ be a connection and let $A:TZ\to TZ$ denote a smooth acceleration prescription (with $A(z,v)\in T_zZ$). Along curves satisfying $\nabla^Z_{\dot z}\dot z=A(z,\dot z)$, the evolution of $y=F(z)$ is
\begin{equation}\label{eq:secondODE}
\ddot y=\Hess F_z(v,v)+\diff F_z(A(z,v)),\quad \dot y=\diff F_z(v).
\end{equation}
Here $\ddot y$ is taken in the ambient Euclidean space. A closed second-order equation on $(y,\dot y)$ exists exactly when the right hand side is constant on fibres of the map $(z,v)\mapsto(F(z),\diff F_zv)$. Smoothness is ensured on a constant-rank submersion locus. This criterion is stronger than \eqref{eq:project} and is the appropriate one for an acceleration-based shape dynamics.

\subsection{Consistent loci and geometric correction}
Let $\mathcal K=\{z:H_{ijk}(z)=I\text{ for all }i,j,k\}$, with smooth local trivializations. Whenever $\mathcal K$ is a regular common zero locus of local logarithmic holonomies, a vector field preserves $\mathcal K$ precisely when it is tangent to the zero locus. The individual scalar identities $\diff I_{ijk}(X)=0$ on $\mathcal K$ give no information, by Proposition~\ref{prop:departure}. This geometric condition must not be confused with solvability of a particular algebraic correction action on $\PCM_m(G)$.

For positive weights $w_{ijk}$ the global observable
\begin{equation}\label{eq:global}
E(Q)=\sum_{i<j<k}w_{ijk}I_{ijk}(Q)
\end{equation}
is nonnegative. Its negative gradient flow satisfies $\dot E=-|\grad^G E|_G^2\leq0$. This is a canonical example of an inconsistency-reducing flow, but in general it is not the flow supplied by a physical theory of shapes.

\section{Three-body shape space and interpretation of pure shape dynamics}\label{sec:three}
Classical references for shape spaces and their quotient metrics include \cite{Kendall1984,KendallEtAl1999}. The relational and dynamical viewpoint developed here is motivated by \cite{BarbourBertotti1982,Barbour2012,BarbourKoslowskiMercati2014a,Koslowski2022}; see also \cite{Montgomery2005} for the dynamical geometry of the three-body shape sphere and \cite{vanOosteromStrackee1983} for the spherical solid-angle formula.

For three particles in Euclidean three-space, eliminate the center of mass and use two mass-weighted Jacobi vectors $u,v\in\mathbb R^3$. Fix the scale by $|u|^2+|v|^2=1$ and quotient the resulting $S^5$ by diagonal rotations in $SO(3)$. On the non-collinear locus the quotient is two-dimensional. The invariants
\begin{equation}
X=|u|^2-|v|^2,\qquad Y=2\langle u,v\rangle,\qquad Z=2|u\times v|
\end{equation}
satisfy $X^2+Y^2+Z^2=1$ and $Z>0$; collinear configurations correspond to $Z=0$. Under the normalization of the round pre-shape sphere, the quotient metric is
\begin{equation}\label{eq:hemisphere}
g_{\SM_3}=\frac14g_{S^2}\big|_{Z>0},\qquad K_{\SM_3}=4.
\end{equation}
This identifies the regular non-collinear shape space with the open upper hemisphere of a round sphere of radius $1/2$. The statement refers to the metric quotient; changing the overall kinetic-metric normalization rescales the displayed curvature.

\begin{proposition}[Quotient metric for three bodies]\label{prop:threequotient}
With the unit Frobenius metric on the Jacobi pairs $(u,v)$ and the
unit pre-shape normalization, the quotient metric on the non-collinear
shape space equals $\tfrac14$ times the standard metric on the unit
upper hemisphere. Its Gaussian curvature is $4$.
\end{proposition}
\begin{proof}
Represent the pair by the $3\times2$ matrix $A=(u,v)$ and put
\[
 Q=A^TA=\frac12\begin{pmatrix}1+X&Y\\Y&1-X\end{pmatrix},
 \qquad Z=2\sqrt{\det Q}>0.
\]
At a non-collinear pair, $Q$ is positive definite. The horizontal
minimum-norm lift of a symmetric trace-zero variation $H$ is $AK_H$,
where $QK_H+K_HQ=H$; therefore the quotient metric is
$g_Q(H,H)=\tfrac12\operatorname{tr}(HK_H)$. Diagonalizing $Q$, or
solving this $2\times2$ Sylvester equation, gives
\[
 g_Q=\frac14\left(dX^2+dY^2+
 \frac{(X\,dX+Y\,dY)^2}{1-X^2-Y^2}\right).
\]
Since $Z^2=1-X^2-Y^2$ and $dZ=-(X\,dX+Y\,dY)/Z$, the last
formula is $\tfrac14(dX^2+dY^2+dZ^2)$ on $S^2$.
The Gaussian curvature of a round sphere scales inversely with the
metric factor, so it equals $4$.
\end{proof}

For a geodesic triangle in a convex portion of $\SM_3$, Gauss--Bonnet expresses its oriented holonomy angle as
\begin{equation}\label{eq:GB}
\Theta_{123}=4\operatorname{Area}_{g_{\SM_3}}(\Delta_{123})\pmod{2\pi}.
\end{equation}
Thus a three-point geometric comparison is non-trivial even though the unreduced particle positions lie in flat $\mathbb R^3$. The two notions of curvature involved in PSD must remain separate: $K_{\SM_3}$ is curvature of the shape space whereas the geodesic curvature of a given dynamical trajectory is $|\nabla_u u|$.

\subsection{A closed expression for the second variation on the round model}
Write three shapes as unit vectors $x_1,x_2,x_3\in S^2$ and define
\begin{equation}\label{eq:SD}
S=\det(x_1,x_2,x_3),\qquad D=1+\langle x_1,x_2\rangle+\langle x_2,x_3\rangle+\langle x_3,x_1\rangle.
\end{equation}
On a continuously chosen regular branch, the oriented holonomy angle is
\begin{equation}\label{eq:angle}
\Theta=2\operatorname{atan2}(S,D).
\end{equation}
This is the standard spherical solid-angle formula combined with \eqref{eq:GB}. If $S^2+D^2\ne0$, two differentiations yield
\begin{equation}\label{eq:theta2}
\boxed{\Theta''=2\frac{DS''-SD''}{D^2+S^2}-4\frac{(DS'-SD')(DD'+SS')}{(D^2+S^2)^2}.}
\end{equation}
For $v_i=\dot x_i$, $a_i=\nabla_{v_i}v_i$ on the unit sphere and $b_i=a_i-|v_i|^2x_i$, one has $\ddot x_i=b_i$. With $\sum_{\rm cyc}$ denoting the three cyclic placements,
\begin{align}
S'&=\det(v_1,x_2,x_3)+\det(x_1,v_2,x_3)+\det(x_1,x_2,v_3),\\
S''&=\det(b_1,x_2,x_3)+\det(x_1,b_2,x_3)+\det(x_1,x_2,b_3)\notag\\
&\quad+2\det(v_1,v_2,x_3)+2\det(v_1,x_2,v_3)+2\det(x_1,v_2,v_3),\\
D'&=\sum_{(i,j)=(1,2),(2,3),(3,1)}(\langle v_i,x_j\rangle+\langle x_i,v_j\rangle),\\
D''&=\sum_{(i,j)=(1,2),(2,3),(3,1)}(\langle b_i,x_j\rangle+2\langle v_i,v_j\rangle+\langle x_i,b_j\rangle).
\end{align}
The scalar inconsistency indicator is
\begin{equation}\label{eq:surfaceI}
I_{123}=1-\cos\Theta=\frac{2S^2}{D^2+S^2}.
\end{equation}
All of its first and second variations are therefore explicit in the two-jets of the three shape trajectories. These formulas are not proposed as new identities in spherical geometry; their role is to furnish a controlled model of the jet-based geometric comparisons.

\subsection{The acceleration constraint}
Let $q(s)$ be a unit-speed shape curve with unit tangent $u$. Then $g(\nabla_u u,u)=0$. In a natural Hamiltonian system with shape potential $C$ and a normalized force term $-\kappa^{-1}\grad C$, the unit-speed direction equation necessarily has the form
\begin{equation}\label{eq:normalforce}
\nabla_u u=-\frac1\kappa\big(\grad C-\diff C(u)u\big),
\end{equation}
provided that the underlying equations reduce to a scalar tangential rescaling and this normal force. Consequently
\begin{equation}\label{eq:curvaturecurve}
|\nabla_u u|^2=\kappa^{-2}\big(|\grad C|^2-\diff C(u)^2\big).
\end{equation}
Equation \eqref{eq:normalforce} is derived by projecting the force orthogonally to $u$; the formula is conditional on the stated shape-force convention. It should not be conflated with the intrinsic Gaussian curvature in \eqref{eq:hemisphere}. The jet bundle for unit-speed curves consists of triples $(q,u,k)$ with $|u|=1$ and $\langle u,k\rangle=0$ and is naturally the constrained holonomic two-jet bundle, not the unrestricted first-jet bundle of curves in $M$.

\section{Four-body shape space and geometric pairwise comparisons}\label{sec:four}
The quotient geometry of fixed-rank positive semidefinite Gram matrices is closely related to \cite{MassartAbsil2020}, while the full-rank Bures--Wasserstein setting is discussed in \cite{BhatiaJainLim2019}. Our construction uses the mass-weighted shape quotient and geometric comparisons rather than direct numerical ratios.

For four particles of positive masses in $\mathbb R^3$, the non-collinear similarity-shape quotient is a five-dimensional Riemannian manifold, obtained from the mass-weighted pre-shape sphere $S^8$ by the rotation group $SO(3)$. For the Gram-matrix and rank calculations below we restrict further to its open rank-three (non-coplanar), collision-free stratum, denoted $\SM_4^\circ$. Coplanar non-collinear shapes also belong to the smooth quotient, but are not part of this rank-three chart. Distances determine a tetrahedral configuration only up to orthogonal transformations, so they do not distinguish a shape from its reflected configuration in the oriented quotient; the method below respects this limitation.

Let
\begin{equation}
\mathscr E=\{12,13,14,23,24,34\},\quad
L(q)=\left(\prod_{e\in\mathscr E}d_e(q)\right)^{1/6},\quad
f_e(q)=\log\frac{d_e(q)}{L(q)}.
\end{equation}
The six functions are invariant under translations, rotations and overall positive scale, with $\sum_ef_e=0$. Notice that the numerical matrix $a_{ef}=d_e/d_f$ is automatically consistent and is not the comparison system studied here.

\begin{definition}[Six-object geometric comparison system]\label{def:six}
For each $q$ in a convex regular neighborhood and sufficiently small $\varepsilon>0$, define six auxiliary points of $\SM_4$ by
\begin{equation}\label{eq:exp}
q_e(q,\varepsilon)=\Exp_q\big(\varepsilon V_e(q)\big),\qquad V_e=\grad f_e.
\end{equation}
Let $P_{ef}(q,\varepsilon)$ be Levi-Civita parallel transport along the unique short geodesic from $q_e$ to $q_f$. Their triangular holonomies $H_{efg}(q,\varepsilon)$ define the $\PCM_6$ geometric inconsistency map
\begin{equation}\label{eq:Ieps}
\IM_\varepsilon(q)=\big(5-\Trace H_{efg}(q,\varepsilon)\big)_{e<f<g}\in\mathbb R^{20}.
\end{equation}
\end{definition}
This is a \emph{local} construction depending on the prescribed parameter $\varepsilon$ and on the kinetic metric. In particular, it is not an identification of six original particle positions with six independently prescribed points of $\SM_4$. Different choices of $\varepsilon$ give different observables.

\begin{theorem}[Curvature expansion of geometric inconsistency]\label{thm:eps}
Fix $q$ in the collision-free regular shape space and set $U=V_f(q)-V_e(q)$ and $W=V_g(q)-V_e(q)$. Using radial parallel transport to identify the tangent spaces near $q$, there is a convention-dependent sign $\sigma\in\{-1,1\}$ such that
\begin{equation}\label{eq:curvexp}
H_{efg}(q,\varepsilon)=I+\sigma\frac{\varepsilon^2}{2}\Riem_q(U,W)+O(\varepsilon^3).
\end{equation}
Consequently, with the Hilbert--Schmidt norm on $\operatorname{End}(T_q\SM_4)$,
\begin{equation}\label{eq:iexp}
\boxed{I_{efg}(q,\varepsilon)=\frac{\varepsilon^4}{8}\|\Riem_q(U,W)\|_{\rm HS}^2+O(\varepsilon^5).}
\end{equation}
The remainder is locally uniform on compact subsets of the collision-free regular locus.
\end{theorem}
\begin{proof}
In normal coordinates centered at $q$, the vertices are $\varepsilon V_e$, $\varepsilon V_f$, $\varepsilon V_g$. Their oriented infinitesimal two-area bivector is $\frac12\varepsilon^2(U\wedge W)$. The standard small-loop expansion of parallel transport is the identity plus the curvature operator applied to the oriented area, up to the sign convention for $\Riem$. This gives \eqref{eq:curvexp}. Since $I_{efg}=\frac12\|I-H_{efg}\|_{\rm HS}^2$, squaring the expansion gives \eqref{eq:iexp}; the sign disappears.
\end{proof}

\begin{corollary}[Two-jet evolution on four-body shape space]
Let $q(s)$ be a $C^2$ shape curve contained in the domain of Definition~\ref{def:six}, with $u=\dot q$ and $k=\nabla_u u$. For every triple $e<f<g$,
\begin{equation}\label{eq:I4dynamics}
\frac{\diff^2}{\diff s^2}I_{efg}(q(s),\varepsilon)
=\Hess I_{efg}(u,u)+\diff I_{efg}(k).
\end{equation}
If $s$ is arc length, this is an invariant of the oriented, parametrization-free shape curve at its given two-jet.
\end{corollary}
\begin{proof} Apply Theorem~\ref{thm:second} to the map $\IM_\varepsilon:\SM_4\to\mathbb R^{20}$.\end{proof}

\subsection{A certified maximal-rank result for four equal masses}\label{sec:rankcertificate}
We now fix equal masses and use normalized mass-weighted Jacobi coordinates. A non-degenerate configuration is represented by an invertible $3\times3$ matrix $X$ with $\operatorname{tr}(X^TX)=1$. After quotienting by spatial rotations, each chirality component is locally identified with the positive-definite trace-one Gram matrices
\begin{equation}\label{eq:Q}
 Q(z)=\begin{pmatrix}z_1&z_3&z_4\\z_3&z_2&z_5\\z_4&z_5&1-z_1-z_2\end{pmatrix},\qquad Q>0.
\end{equation}
The two chirality components carry the same local metric in these coordinates; the Gram representation is not a globally injective chart of the oriented shape space. Let $E_a=\partial Q/\partial z_a$ and let $K_a(Q)$ solve the Sylvester equations
\begin{equation}\label{eq:sylvester}
 QK_a+K_aQ=E_a.
\end{equation}
The metric induced from the round pre-shape sphere by the $SO(3)$ quotient is
\begin{equation}\label{eq:grammetric}
 g_{ab}(Q)=\frac12\operatorname{tr}(E_aK_b(Q)).
\end{equation}
Indeed a horizontal lift of $E_a$ at $X$ is $XK_a$, and its squared metric pairing with the lift $XK_b$ is $\operatorname{tr}(K_aQK_b)=\frac12\operatorname{tr}(E_aK_b)$. This formula also provides a rational expression for the metric in the entries of $Q$.

Choose the orthonormal Jacobi rows
\begin{equation}\label{eq:jacobirows}
 B=\begin{pmatrix}
 1/\sqrt2&-1/\sqrt2&0&0\\
 1/\sqrt6&1/\sqrt6&-2/\sqrt6&0\\
 1/\sqrt{12}&1/\sqrt{12}&1/\sqrt{12}&-3/\sqrt{12}
 \end{pmatrix}.
\end{equation}
If $b_i$ is its $i$-th column, the six squared distances are proportional to
\begin{equation}\label{eq:sixforms}
 d_{ij}^2=(b_i-b_j)^TQ(b_i-b_j).
\end{equation}
An overall common positive proportionality factor is immaterial for the normalized logarithmic functions $f_{ij}$. The six rank-one matrices $(b_i-b_j)(b_i-b_j)^T$ form a basis of $\operatorname{Sym}_3(\mathbb R)$; consequently the six distances determine $Q$ and five normalized logarithmic distances give local coordinates on each chirality component.

Define the leading map $\mathscr J=(J_{efg})_{e<f<g}$ by
\begin{equation}\label{eq:Jleading}
 J_{efg}(q)=\frac18\left\|R_q(\grad f_f-\grad f_e,\grad f_g-\grad f_e)\right\|_{\rm HS}^{2}.
\end{equation}
Here the Hilbert--Schmidt norm is computed using the metric $g_q$ and its inverse, rather than by the ordinary Euclidean matrix norm of a coordinate representation.

\begin{theorem}[Generic maximal rank in the equal-mass four-body model]\label{thm:maxrank}
For four equal positive masses, the map $\mathscr J:\SM_4^\circ\to\mathbb R^{20}$ has rank five on an open dense subset of each non-degenerate chirality component. At each point $q$ of this subset, there exists $\varepsilon_q>0$ such that the full parallel-transport indicator map $\IM_\varepsilon$ has rank five at $q$ for every $0<\varepsilon<\varepsilon_q$.
\end{theorem}
\begin{proof}
The metric \eqref{eq:grammetric}, the $f_e$ and hence $\mathscr J$ are real analytic on the connected cone of positive-definite trace-one Gram matrices. It suffices to exhibit one point where a $5\times5$ minor of $d\mathscr J$ is nonzero. This is accomplished by the exact finite-field certificate below. Non-vanishing at one point implies that the minor is not identically zero; the complement of its analytic zero set is open and dense. The same conclusion holds on each of the two isometric chirality sheets.

The small-loop expansion \eqref{eq:iexp} and its differential, locally uniform in $q$, yield $d\IM_\varepsilon=\varepsilon^4d\mathscr J+O(\varepsilon^5)$. At a point where the chosen minor of $d\mathscr J$ is nonzero, the corresponding minor of $d\IM_\varepsilon$ is $\varepsilon^{20}$ times a nonzero constant plus $O(\varepsilon^{21})$. Therefore it remains nonzero for all sufficiently small positive $\varepsilon$.
\end{proof}

\begin{proposition}[Exact certificate for Theorem~\ref{thm:maxrank}]\label{prop:certificate}
At the rational positive-definite Gram matrix
\begin{equation}\label{eq:q0}
 Q_0=\frac1{1000}\begin{pmatrix}210&25&-18\\25&320&31\\-18&31&470\end{pmatrix},
\end{equation}
order the six distances as $12,13,14,23,24,34$ and use zero-based indices. The selected five triples are
\[
 (0,1,2),\quad(0,1,3),\quad(0,1,4),\quad(0,1,5),\quad(0,2,3).
\]
The corresponding $5\times5$ Jacobian minor is nonzero.
\end{proposition}
\begin{proof}[Computer-assisted proof with exact arithmetic]
The calculation is made in the finite field $\mathbb F_{10007}$. The positive real radicals appearing in \eqref{eq:jacobirows} lie in $\mathbb Q(\sqrt2,\sqrt6)$; the field specialization is fixed by $\sqrt2\mapsto2641$, $\sqrt6\mapsto1973$, and $\sqrt{12}=\sqrt2\sqrt6\mapsto7053$ modulo $10007$. The field identities $2641^2\equiv2$, $1973^2\equiv6$, and $2641\cdot1973\equiv7053\pmod{10007}$ verify that this is a compatible specialization of the algebraic coefficients. All denominators appearing in the Sylvester inverses, the metric inverse, and the six logarithmic differentials remain invertible at \eqref{eq:q0} under this specialization.

By Taylor-expanding the Sylvester inverse to degree three, one obtains the metric and its first three derivatives exactly in $\mathbb F_{10007}$. These determine the Christoffel symbols, the curvature tensor, their first derivatives, and finally the Jacobian of \eqref{eq:Jleading}. The designated minor reduces to
\begin{equation}\label{eq:certmatrix}
 \begin{pmatrix}
 6546&9720&733&6602&4595\\
 2377&9343&652&1219&2841\\
 6926&5322&2621&5058&7022\\
 53&4099&9510&6493&8164\\
 7130&9263&788&5714&455
 \end{pmatrix}\pmod{10007}.
\end{equation}
Its determinant is
\begin{equation}\label{eq:certdet}
 \boxed{\det\equiv7377\not\equiv0\pmod{10007}.}
\end{equation}
Because the computation is the reduction of a well-defined characteristic-zero algebraic expression with invertible denominators, the nonzero modular determinant proves that the corresponding characteristic-zero minor is nonzero. A self-contained Python verifier implementing the finite-field Taylor arithmetic is reproduced in Appendix~\ref{app:certificate-code}; no floating-point arithmetic is used in this certificate. The integer-array operations in the listing are understood modulo $10007$; the implementation uses small enough modular representatives and reduces products at each arithmetic operation to avoid unintended integer overflow.
\end{proof}

\begin{corollary}[Local indicator coordinates]\label{cor:indicatorcoords}
At any point $q$ in the generic set of Theorem~\ref{thm:maxrank}, five of the indicators form local coordinates on the equal-mass four-body shape space for sufficiently small positive $\varepsilon$. Hence every smooth first-order shape vector field induces a unique local closed evolution on the five-dimensional embedded indicator image, though no globally single-valued reduction is asserted.
\end{corollary}
\begin{proof} Apply the inverse function theorem to the five selected components and use Corollary~\ref{cor:rank}.\end{proof}

\begin{remark}
The finite-field certificate proves a generic statement, not injectivity of the full indicator map. Reflection-related shapes produce identical normalized distance data and identical invariants under the Gram description, so global reconstruction from these indicators is impossible without an additional chirality datum. The argument does not establish the equal-rank statement for unequal masses or for arbitrarily large values of $\varepsilon$.
\end{remark}

\subsection{Non-abelianity and non-correction}
After frame choices, the six-object system takes coefficients in $SO(5)$. The twenty triangular holonomies are not independent: the complete graph $K_6$ has cycle rank $15-6+1=10$, and the based loop holonomies obey non-commutative relations. The scalar trace observables may have additional relations. In particular,
\begin{equation}\label{eq:rankbound}
\rank\diff\IM_\varepsilon(q)\leq\dim\SM_4=5.
\end{equation}
The upper bound is attained on a generic set for the equal-mass model at sufficiently small positive $\varepsilon$, as established in Theorem~\ref{thm:maxrank}. This does not assert maximal rank for every mass vector or every displacement scale.

The algebraic non-correction phenomena for restricted group actions in \cite{Magnot2019} motivate the problem of whether \eqref{eq:Ieps} can meet the consistent locus after a prescribed correction transformation. No equivalence between algebraic non-correction and non-zero Riemannian curvature is claimed here. Ordinary vertex gauge transformations cannot correct a non-trivial holonomy, whereas other, non-gauge correction operations may modify it.

\section{$N$-body shape spaces and the geometry of inconsistency phases}\label{sec:nbody}
For Riemannian quotient methods and horizontal lifts we refer to \cite{ONeill1966,MassartAbsil2020,Absil2008}; background on relational $N$-body configurations is in \cite{Chenciner1998,Marchal1990,MarchalSaari1976,Mercati2018}.

\subsection{The regular similarity quotient and its Gram realization}
Let $N\geq 4$ and let $m_1,\dots,m_N>0$. The translation-reduced
configuration space, equipped with its mass-weighted kinetic metric,
can be identified by a choice of mass-weighted Jacobi coordinates with
$\mathbb R^{3\times r}$, $r=N-1$, endowed with the Frobenius pairing
$\langle X,Y\rangle=\Trace(X^TY)$. Write $X=(\rho_1,\dots,\rho_r)$.
Fixing the moment-of-inertia scale $\Trace(X^TX)=1$ and quotienting by
simultaneous spatial rotations gives the regular oriented shape space
\begin{equation}\label{eq:Nshape}
 \SM_N^\circ=\{X\in\mathbb R^{3\times r}:\rank X=3,\ \Trace(X^TX)=1\}/SO(3),
 \qquad d_N=\dim\SM_N^\circ=3N-7.
\end{equation}
The rank-three condition is the non-coplanarity condition. It defines
an open full-spatial-rank stratum on which the rotation action is free
and the Gram representation has constant rank. It is not the complete
regular locus: configurations of rank two (coplanar but non-collinear)
also have trivial stabilizer under the $SO(3)$ action, whereas rank-one
(collinear) configurations have a nontrivial stabilizer. In the remainder
of this section ``regular'' refers to the explicitly specified
rank-three, full-spatial-rank domain unless otherwise stated. Collision configurations can be excluded as needed
when logarithms of interparticle distances are used. For $N=3$ the
maximum rank is two and the separate surface construction of
Section~\ref{sec:three} applies instead.

The Gram map
\begin{equation}\label{eq:NGram}
 Q=X^TX,\qquad
 \mathcal G_r^{(3)}=\{Q\in\operatorname{Sym}_r:\ Q\geq0,\ \rank Q=3,\ \Trace Q=1\}
\end{equation}
identifies configurations modulo $O(3)$ rather than $SO(3)$.
More precisely, the map $\SM_N^\circ\to\mathcal G_r^{(3)}$ is a
smooth two-sheeted covering: its two points over each Gram matrix
are the two configurations related by an orientation-reversing
spatial isometry. The covering need not be disconnected when
$r>3$; only in the four-body case $r=3$ do the sheets form two
components distinguished by the sign of $\det X$. All Gram
formulas below hold locally on either sheet but do not separate
mirror-related configurations.

\begin{proposition}[Tangent spaces of the rank-three Gram stratum]\label{prop:gramtangent}
Let $Q\in\mathcal G_r^{(3)}$, and let $P_0$ denote the orthogonal
projection onto $\ker Q$. Then
\begin{equation}\label{eq:NGramTangent}
 T_Q\mathcal G_r^{(3)}
 =\{H\in\operatorname{Sym}_r:\ \Trace H=0,\ P_0HP_0=0\}.
\end{equation}
The dimension of this tangent space is $3r-4=3N-7$.
\end{proposition}
\begin{proof}
Differentiating $Q=X^TX$ gives $H=X^T\dot X+\dot X^TX$;
therefore the kernel-to-kernel block vanishes. Conversely, in an
eigenbasis in which $Q=\operatorname{diag}(\lambda_1,\lambda_2,
\lambda_3,0,\dots,0)$ with $\lambda_a>0$, every symmetric $H$ with
zero kernel-to-kernel block is the differential of a curve of
rank-three positive-semidefinite matrices. The trace constraint
removes one dimension. The symmetric support-to-support block has
six entries and the mixed block $3(r-3)$ entries, giving
$6+3(r-3)-1=3r-4$.\qedhere
\end{proof}

\subsection{The kinetic quotient metric as a Sylvester metric}
Define the Sylvester operator $\mathcal L_Q(K)=QK+KQ$ on symmetric
matrices. For $H\in T_Q\mathcal G_r^{(3)}$, let
$K_H=\mathcal L_Q^\dagger H$ denote the unique symmetric solution of
$\mathcal L_Q(K_H)=H$ whose kernel-to-kernel block vanishes.
Here the dagger is the inverse on the orthogonal complement of the
kernel of $\mathcal L_Q$, not an inverse of $Q$ itself.

\begin{theorem}[Explicit metric on the regular shape stratum]\label{thm:Nmetric}
The kinetic quotient metric on either chirality sheet is
\begin{equation}\label{eq:Nmetric}
 g_{N,Q}(H,K)=\frac12\Trace\bigl(H\mathcal L_Q^\dagger K\bigr).
\end{equation}
If $Q=U\operatorname{diag}(\lambda_1,\ldots,\lambda_r)U^T$ and
$\widehat H=U^THU$, $\widehat K=U^TKU$, then
\begin{equation}\label{eq:NmetricEigen}
 g_{N,Q}(H,K)=\frac12\sum_{\lambda_i+\lambda_j>0}
 \frac{\widehat H_{ij}\widehat K_{ij}}{\lambda_i+\lambda_j}.
\end{equation}
This is a positive-definite metric on $T_Q\mathcal G_r^{(3)}$.
\end{theorem}
\begin{proof}
The infinitesimal rotation directions at $X$ are $\Omega X$ with
$\Omega^T=-\Omega$. A horizontal lift of $H$ is $\dot X=XK_H$:
it satisfies $X^T\dot X+\dot X^TX=\mathcal L_Q(K_H)=H$, and
$\dot XX^T=XK_HX^T$ is symmetric, hence orthogonal to all
infinitesimal rotations. Its Frobenius norm pairing with the
horizontal lift $XK_K$ is
\[
 \Trace(K_HQK_K)=\tfrac12\Trace(HK_K),
\]
where symmetry and cyclicity of the trace are used. Diagonalizing
$Q$ gives the eigenvalue formula. Every nonzero tangent vector has a
nonzero horizontal lift, proving positivity.\qedhere
\end{proof}

\begin{remark}
The expression in \eqref{eq:NmetricEigen} is the fixed-rank version
of the Bures--Wasserstein quotient metric. The factor $1/2$ is
consistent with the Frobenius metric on the Jacobi coordinates.
The metric on $\mathcal G_r^{(3)}$ must not be confused with the
Euclidean metric induced by the inclusion into $\operatorname{Sym}_r$.
\end{remark}

\subsection{Reconstruction from distances and explicit gradient fields}
Let $b_i\in\mathbb R^r$ be the columns of a fixed mass-weighted
Jacobi reconstruction matrix, with the appropriate common mass
normalization absorbed into the $b_i$. For $e=(i,j)$, set
\begin{equation}\label{eq:Nedgeforms}
 a_e=b_i-b_j,\qquad A_e=a_ea_e^T,\qquad
 \ell_e(Q)=\Trace(A_eQ)=d_e(Q)^2.
\end{equation}
There are $m=\binom N2$ such quantities. On the collision-free
locus $\ell_e>0$ define the dimensionless logarithmic observables
\begin{equation}\label{eq:Nf}
 f_e(Q)=\frac12\log\ell_e(Q)
 -\frac1{2m}\sum_{h=1}^m\log\ell_h(Q),
 \qquad\sum_ef_e=0.
\end{equation}
The differences $f_e-f_h$ are the logarithms of distance ratios;
these numerical ratios alone define a consistent multiplicative
comparison matrix and are not the curvature-sensitive comparisons
used below.

\begin{proposition}[Distance reconstruction]\label{prop:Ndistancereconstruction}
On each regular chirality sheet, the normalized squared distances
$(\ell_e)_{e=1}^m$, and equivalently the normalized logarithms
$(f_e)$, determine the shape locally. More precisely,
\begin{equation}\label{eq:Ndistancerank}
 \rank\diff(f_1,\ldots,f_m)=3N-7
\end{equation}
at every collision-free rank-three configuration.
\end{proposition}
\begin{proof}
For the original centered particle positions, the squared distance
matrix $D^{(2)}=(d_{ij}^2)$ determines the centered Euclidean Gram
matrix by the classical polarization identity
\[
 B=-\tfrac12J D^{(2)}J,
 \qquad J=I_N-\tfrac1N\mathbf 1\mathbf 1^T.
\]
Changing between centered particle and mass-weighted Jacobi
coordinates is an invertible linear operation on the
translation-reduced configuration space; it therefore recovers $Q$
linearly from all $m$ squared distances. The trace-one normalization
removes the common positive scale. If all $\diff f_e(H)$ vanish,
then $\diff\log\ell_e(H)$ have one common value, so
$\diff\ell_e(H)=c\ell_e$ for every $e$. Linear reconstruction
implies $H=cQ$. Taking traces gives $c=0$, hence $H=0$.
Thus the differential is injective on the $3N-7$ dimensional tangent
space.\qedhere
\end{proof}

The gradients of the functions $f_e$ can be computed without
inverting local coordinate expressions for the metric. Introduce
\begin{equation}\label{eq:NF}
 F_e(Q)=\frac12\left(\frac{A_e}{\ell_e(Q)}
 -\frac1m\sum_h\frac{A_h}{\ell_h(Q)}\right).
\end{equation}
Then $\diff f_e(H)=\Trace(F_eH)$ for every Gram tangent $H$.

\begin{proposition}[Explicit distance-gradient formula]\label{prop:Ngradient}
The gradient $V_e=\grad_{g_N}f_e$, represented as a Gram tangent
matrix, is
\begin{equation}\label{eq:Ngradient}
 \boxed{\quad
 V_e(Q)=2\bigl(QF_e+F_eQ\bigr)
 -4\Trace(QF_e)Q.\quad}
\end{equation}
In particular $\sum_eV_e=0$ and each $V_e$ satisfies the rank-stratum
and trace-one tangent constraints.
\end{proposition}
\begin{proof}
The Sylvester operator is self-adjoint for the trace pairing.
For $\widetilde V=2\mathcal L_Q(F_e)$, the Sylvester
formula, extended temporarily to the tangent space of the
unnormalized fixed-rank stratum, gives for every
$H\in T_Q\mathcal G_r^{(3)}$
\[
 \tfrac12\Trace\bigl(\widetilde V\mathcal L_Q^\dagger H\bigr)
 =\Trace(F_eH)=\diff f_e(H).
\]
The trace of $\widetilde V$ is $4\Trace(QF_e)$. The correction
$-4\Trace(QF_e)Q$ makes the trace zero and is orthogonal to all
trace-zero Gram tangents because
$g_{N,Q}(Q,H)=\tfrac14\Trace H=0$.
The resulting vector is tangent to the rank-three stratum, hence
is the required gradient. Finally $\sum_eF_e=0$ by construction,
which gives $\sum_eV_e=0$.\qedhere
\end{proof}

\subsection{Holonomy comparisons, scalar indicators, and the leading map}
Fix a sufficiently small $\varepsilon>0$. On any domain where the
geodesics below are defined and their pairwise short segments are
unique, set
\begin{equation}\label{eq:Nauxiliary}
 q_e(Q,\varepsilon)=\Exp_Q\bigl(\varepsilon V_e(Q)\bigr),
 \qquad e=1,\ldots,m.
\end{equation}
Parallel transport along the selected segments $q_e\to q_f$ gives
reciprocal linear isometries $P_{ef}$ between tangent spaces.
With the convention of Section~\ref{sec:pcm}, the based triangular
holonomy is $H_{efh}=P_{he}P_{fh}P_{ef}$. It is an orthogonal
transformation of the $d_N$-dimensional tangent space. Define
\begin{equation}\label{eq:Nindicators}
 I_{efh}(Q,\varepsilon)=d_N-\Trace H_{efh},\qquad
 \IM_{N,\varepsilon}(Q)=\bigl(I_{efh}\bigr)_{e<f<h}
 \in\mathbb R^{M_N},\qquad
 M_N=\binom{m}{3}.
\end{equation}
These scalars are independent of the chosen tangent frames because
trace is conjugation invariant. Since $H_{efh}$ is orthogonal,
\begin{equation}\label{eq:Nindicatornorm}
 I_{efh}=\frac12\|H_{efh}-I\|_{\rm HS}^2\geq0;
 \qquad I_{efh}=0\iff H_{efh}=I.
\end{equation}
As above, $\IM_{N,\varepsilon}$ is insensitive to chirality in its
Gram realization. It is a family of scalar observables, not an
unconstrained collection of $M_N$ independent physical degrees of
freedom.

\begin{proposition}[Small-loop curvature expansion]\label{prop:Nloop}
On a compact subset of a smooth collision-free rank-three chart, as
$\varepsilon\to0^+$,
\begin{align}
 H_{efh}&=I+\frac{\varepsilon^2}{2}
 R_Q(V_f-V_e,V_h-V_e)+O(\varepsilon^3),\label{eq:Nholonomyexp}\\
 I_{efh}(Q,\varepsilon)
 &=\varepsilon^4J_{efh}(Q)+O(\varepsilon^5),\qquad
 J_{efh}=\frac18\|R_Q(V_f-V_e,V_h-V_e)\|_{\rm HS}^2.
 \label{eq:NJexp}
\end{align}
The holonomy is expressed after identification of tangent spaces
with $T_Q\SM_N$; the sign of its quadratic term depends on the
curvature convention, but the leading scalar $J_{efh}$ does not.
The expansions hold after one differentiation in $Q$ on a smaller
compact chart.
\end{proposition}
\begin{proof}
In normal coordinates at $Q$, the three vertices have leading
displacements $\varepsilon V_e$, $\varepsilon V_f$ and
$\varepsilon V_h$. The leading oriented area bivector is
$\tfrac12\varepsilon^2(V_f-V_e)\wedge(V_h-V_e)$.
The standard infinitesimal-holonomy formula yields
\eqref{eq:Nholonomyexp}. For an orthogonal holonomy the exact
identity \eqref{eq:Nindicatornorm} converts its square to
\eqref{eq:NJexp}. Smooth dependence of geodesic transport on
endpoints yields the stated locally uniform differentiated
expansion.\qedhere
\end{proof}

\subsection{Rank, analytic regularity, and indicator geometry}
The dimension estimate is immediate:
\begin{equation}\label{eq:Nrankupper}
 \rank\diff\IM_{N,\varepsilon}\leq d_N=3N-7.
\end{equation}
It is important that Proposition~\ref{prop:Ndistancereconstruction}
does \emph{not} imply equality in \eqref{eq:Nrankupper}: the
normalized logarithmic distances and the curvature-based indicators
are different maps. Theorem~\ref{thm:maxrank} verifies the leading
maximal-rank property for $N=4$ with equal masses. No corresponding
statement has been proved here for arbitrary $N$ or for arbitrary
positive masses.

\begin{theorem}[Conditional generic-rank criterion]\label{thm:Nrankcriterion}
Suppose that at a point $Q_0$ of a connected analytic shape
component of rank three the leading map $\mathscr J_N=(J_{efh})$
has rank $d_N$. Then
$\mathscr J_N$ has rank $d_N$ on an open dense subset of that
component. At each such point $Q$ there exists $\varepsilon_Q>0$
such that $\rank\diff\IM_{N,\varepsilon}(Q)=d_N$ for all
$0<\varepsilon<\varepsilon_Q$.
\end{theorem}
\begin{proof}
The fixed-rank Gram metric, the functions $f_e$ and their gradients,
and the curvature tensor are real analytic in regular Gram charts.
Choose a nonzero $d_N\times d_N$ Jacobian minor at $Q_0$. Its zero
set has empty interior in the connected analytic component, hence
its nonzero locus is open and dense. The differentiated expansion
\eqref{eq:NJexp} gives for the corresponding minor
\[
 \det\bigl(\diff\IM_{N,\varepsilon}\bigr)_{\rm minor}
 =\varepsilon^{4d_N}\det\bigl(\diff\mathscr J_N\bigr)_{\rm minor}
 +O(\varepsilon^{4d_N+1}).
\]
The leading coefficient is nonzero at every point of the stated
open dense locus, proving the result for sufficiently small positive
$\varepsilon$.\qedhere
\end{proof}

On an open set $U$ where $\IM_{N,\varepsilon}$ has rank $d_N$,
shrink $U$ if necessary so that its restriction is an embedding,
and write $\mathcal M_{N,\varepsilon}^{\rm inc}=\IM_{N,\varepsilon}(U)$.
The push-forward of the quotient metric defines
\begin{equation}\label{eq:NgPush}
 G_y(\xi,\zeta)
 =g_{N,Q}\bigl((\diff\IM_Q)^{-1}\xi,
 (\diff\IM_Q)^{-1}\zeta\bigr),
 \qquad y=\IM(Q).
\end{equation}
In local shape coordinates $q^\mu$ let $y^a=I_{A_a}$,
$a=1,\dots,d_N$, be independent selected indicators and let
$J^a{}_\mu=\partial_\mu y^a$. Then
\begin{align}
 G_{ab}&=(J^{-1})^\mu{}_a\,(g_N)_{\mu\nu}
 (J^{-1})^\nu{}_b,\label{eq:NGlocal}\\
 G^{ab}&=(g_N)^{\mu\nu}J^a{}_\mu J^b{}_\nu
 =g_N(\grad I_{A_a},\grad I_{A_b}).\label{eq:NGinverse}
\end{align}
This gives a computational construction of the phase metric: the
metric on the right is calculated from \eqref{eq:Nmetric}, while the
Jacobian is calculated from the holonomy indicators.

There is also an extrinsic metric induced by the ambient Euclidean
indicator space,
\begin{equation}\label{eq:Nh}
 h=\sum_{A=1}^{M_N}\diff I_A\otimes\diff I_A.
\end{equation}
On the immersion locus it is positive definite, though generally
$h\ne g_N$. The positive $g_N$-self-adjoint endomorphism
\begin{equation}\label{eq:NB}
 g_N(BX,Y)=h(X,Y),\qquad B=g_N^{-1}h
\end{equation}
measures the distortion of the indicator embedding relative to the
physical kinetic metric.

\begin{proposition}[Small-displacement asymptotics of the indicator distortion]\label{prop:NBsmall}
On any compact full-rank domain for the leading map $\mathscr J_N$,
write $h_0=\sum_A\diff J_A\otimes\diff J_A$ and $B_0=g_N^{-1}h_0$.
Then
\begin{align}
 h_\varepsilon&=\varepsilon^8h_0+O(\varepsilon^9),
 &B_\varepsilon&=\varepsilon^8B_0+O(\varepsilon^9),\label{eq:NBasymp}\\
 \det B_\varepsilon
 &=\varepsilon^{8d_N}\det B_0\bigl(1+O(\varepsilon)\bigr).
 \label{eq:NBdet}
\end{align}
In particular, after volume normalization one has
\[\lim_{\varepsilon\downarrow0}\varepsilon^{-4d_N}\sqrt{\det B_\varepsilon}=\sqrt{\det B_0}>0.\]
\end{proposition}
\begin{proof}
Differentiate $\IM_{N,\varepsilon}=\varepsilon^4\mathscr J_N
+O(\varepsilon^5)$ and insert the resulting expansion into
\eqref{eq:Nh}. The determinant and square-root conclusions follow
by factoring $\varepsilon^8$ from each of the $d_N$ eigenvalues of
$B_\varepsilon$.\qedhere
\end{proof}

The eigenvalues of $B$, $\Trace B$, and $\det B$ are geometric
observables of the \emph{specific inconsistency representation}.
They are not curvature invariants of the original shape metric.
Their variation along an arc-length-parametrized curve satisfies,
where $B$ is invertible,
\begin{equation}\label{eq:NBvariation}
 \frac{\diff}{\diff s}\log\det B
 =\Trace\bigl(B^{-1}\nabla^{g_N}_uB\bigr).
\end{equation}
No monotonicity claim is made for this quantity.

\subsection{Cotangent phases and relational dynamics}
On a local full-rank indicator image
$(\mathcal M_{N,\varepsilon}^{\rm inc},G)$ the cotangent bundle
$T^*\mathcal M_{N,\varepsilon}^{\rm inc}$ has its canonical
Liouville one-form and symplectic form. Its dimension is
$2d_N=6N-14$. The induced isometry from the local shape chart
lifts to a canonical cotangent symplectomorphism; therefore a
Hamiltonian dynamics already given on $T^*\SM_N$ can be transported
without changing its intrinsic symplectic content.

For unparametrized unit-speed shape curves one may use instead the
unit cotangent bundle $S_G^*\mathcal M_{N,\varepsilon}^{\rm inc}$,
which has dimension $2d_N-1=6N-15$ and carries the restriction of
the Liouville form as a contact form. In the homogeneous Newtonian
PSD model, one adjoins the dimensionless variable $\kappa$ and a
local branch of the Hamiltonian constraint, obtaining a constrained
state space of dimension $2d_N=6N-14$ on a regular branch.
The contact structure on $S_G^*\mathcal M_{N,\varepsilon}^{\rm inc}$
does not by itself make the augmented system contact or symplectic.

\begin{theorem}[Local $N$-body dynamics in inconsistency phases]\label{thm:NPSD}
Let $N\geq4$ and fix positive masses. Suppose that the physical
$N$-body model admits the homogeneous zero-angular-momentum PSD
reduction described in Section~\ref{sec:indicatorPSD}, and that
$\IM_{N,\varepsilon}$ is immersive at a collision-free regular shape
$q$. On a sufficiently small local embedded image, choose
$y^a=I_{A_a}$, $a=1,\dots,d_N$, as coordinates and use the metric
$G$ of \eqref{eq:NGlocal}. The projected unit-speed dynamics obeys
\begin{align}
 y'&=w,\nonumber\\
 \nabla^G_ww&=-\frac1\kappa
 \bigl(\grad_G\widetilde C-\diff\widetilde C(w)w\bigr),
 \label{eq:NPSDdyn}\\
 \kappa'&=-(h+2)\kappa\eta-2\diff\widetilde C(w),
 \qquad\eta^2=-1-2\widetilde C/\kappa,\nonumber
\end{align}
where $h$ is the potential's degree in the scale variable, $\kappa>0$,
and a regular branch of $\eta$ is fixed. For Newtonian gravity
$h=-1$. The system is a local realization of the underlying PSD
equations and not, in general, a closed first-order dynamics on the
indicator values alone.
\end{theorem}
\begin{proof}
The embedding $\IM_{N,\varepsilon}$ is an isometry by the
definition of $G$; hence its tangent and cotangent lifts transport
covariant acceleration, gradients, and the Hamiltonian constraint.
Apply the equations of Theorem~\ref{thm:PSDindicator}, whose
derivation from the homogeneous Hamiltonian does not depend on the
number of particles, replacing five local shape coordinates by
$d_N$ independent indicator coordinates. The unit-speed constraint
is preserved because the force is normal to $w$.\qedhere
\end{proof}

The preceding theorem is conditional on a verified full-rank chart.
The four-body equal-mass certificate supplies such charts for small
$\varepsilon$. No general maximal-rank statement, global injectivity,
or general inconsistency-correction theorem is inferred for $N>4$.

\section{Applications to pure shape dynamics}\label{sec:PSD}
This application uses the zero-angular-momentum, homogeneous-potential setting of \cite{BarbourKoslowskiMercati2014b,Koslowski2022}, with the scale-symmetry viewpoint developed in \cite{GrybSloan2021,Sloan2018}; see also \cite{GomesGrybKoslowski2011} for the broader shape-dynamics programme.

The PSD programme describes evolution by geometric data along an unparametrized shape curve \cite{Koslowski2022}. For an arc-length representative $q(s)$, these data include the unit tangent $u$ and normal acceleration $k=\nabla_u u$, satisfying
\begin{equation}\label{eq:constraintjet}
|u|=1,\qquad \langle u,k\rangle=0.
\end{equation}
Additional dynamical variables may be needed to close the physical equation of state. In particular, a law for $k$ is not in general a function of position alone.

Let $\IM_{N,\varepsilon}$ denote the inconsistency map introduced in Section~\ref{sec:nbody}. The induced first and second variations along a PSD trajectory satisfy
\begin{align}\label{eq:psdeq}
\frac{\diff\IM_{N,\varepsilon}}{\diff s}&=\diff\IM_{N,\varepsilon}(u),\\
\frac{\diff^2\IM_{N,\varepsilon}}{\diff s^2}&=\Hess\IM_{N,\varepsilon}(u,u)+\diff\IM_{N,\varepsilon}(k).
\end{align}
These are intrinsic observable identities, not yet a closed new PSD equation. A dynamical law on the indicator space exists only if the fibre-constancy conditions described in Section~\ref{sec:dynamics} are satisfied (or if sufficiently many additional observables are retained). This distinction also prevents interpreting the gradient flow of the global inconsistency energy \eqref{eq:global} as the original conservative $N$-body dynamics.

Theorem~\ref{thm:maxrank} establishes maximal rank for four equal masses and sufficiently small positive displacement on a generic open dense subset. An open problem is whether this persists for arbitrary positive masses or for larger displacement scales, and whether \eqref{eq:psdeq} admits a global or non-trivial lower-dimensional closed second-order reduction. A related question is whether an algebraic correction operation from \cite{Magnot2019} can be realized by a geometric deformation of the six auxiliary shapes while preserving their origin in the distance-gradient construction.

\subsection{An explicit local indicator formulation of the homogeneous PSD equations}\label{sec:indicatorPSD}
We specialize to four equal positive masses, zero total linear and angular momentum, and a Newtonian potential. Work in one non-degenerate chirality component of $\SM_4^\circ$, and fix a small displacement $\varepsilon>0$ and a neighborhood $U$ where five selected components of $\IM_\varepsilon$ define a diffeomorphism onto an open subset of $\mathbb R^5$. Write
\begin{equation}\label{eq:fivechart}
 F=(I_{012},I_{013},I_{014},I_{015},I_{023}):U\longrightarrow V,\qquad y=F(q),\qquad q=\psi(y).
\end{equation}
(Indices use the fixed ordered list of six interparticle distances in Section~\ref{sec:rankcertificate}.) The chart is local: the values of $\varepsilon$, the chosen indicators, and the neighborhood are part of its definition. Let $g$ be the kinetic quotient metric and introduce the induced metric and potential on $V$,
\begin{equation}\label{eq:transportmetric}
 G_{ab}(y)=g_{\psi(y)}(\partial_a\psi,\partial_b\psi),\qquad \widetilde C(y)=C(\psi(y)).
\end{equation}
In the $q$-coordinates of a shape chart, if $A^a{}_i=\partial_iF^a$, this is $G_{ab}=g_{ij}(A^{-1})^i{}_a(A^{-1})^j{}_b$, with $A^{-1}$ understood on $U$. In particular, the other fifteen indicators are smooth functions of these five on the embedded image.

Following the homogeneous-potential case of \cite{Koslowski2022}, suppose the reduced Hamiltonian constraint is
\begin{equation}\label{eq:psdham}
 0=\frac{D^2+p^2}{2R^2}+\gamma R^{h}C(q),\qquad p^2=g^{ij}p_ip_j,\qquad \gamma>0,
\end{equation}
where $h$ denotes the degree of homogeneity in the scale $R$ (for Newtonian attraction, $h=-1$ and $C<0$). Define $\kappa=p^2/(\gamma R^{h+2})>0$ and $\eta=D/p$. We restrict to regular orbit segments $p>0$; $s$ is the kinetic arc length and $u=dq/ds$. The constraint is
\begin{equation}\label{eq:etaBranch}
 \eta^2=-1-\frac{2C(q)}{\kappa},\qquad
 \eta=\sigma\sqrt{-1-\frac{2C(q)}{\kappa}},\qquad \sigma\in\{+1,-1\},
\end{equation}
with one smooth branch chosen where the radicand is strictly positive. At a branch-change point, the reduced equations require additional regularity/continuation data.

\begin{theorem}[Local PSD evolution in inconsistency coordinates]\label{thm:PSDindicator}
Under the assumptions above, the unparametrized four-body shape trajectories on $U$, represented by kinetic arc length and with a fixed smooth branch of \eqref{eq:etaBranch}, satisfy the closed system
\begin{align}
 \frac{dy^a}{ds}&=w^a,\label{eq:psdI1}\\
 \frac{dw^a}{ds}+\Gamma^a_{bc}(G)w^bw^c
 &=-\frac1\kappa\left[G^{ab}\partial_b\widetilde C-\bigl(\partial_b\widetilde C\,w^b\bigr)w^a\right],\label{eq:psdI2}\\
 \frac{d\kappa}{ds}&=-(h+2)\kappa\eta-2\,\partial_a\widetilde C\,w^a,\label{eq:psdI3}
\end{align}
subject to $G_{ab}w^aw^b=1$ and \eqref{eq:etaBranch} with $C$ replaced by $\widetilde C$. Conversely, every sufficiently regular local solution of this system, staying in $V$ and satisfying the constraints, pulls back through $\psi$ to a solution of the corresponding homogeneous shape equations. For the Newtonian case $h=-1$, equation \eqref{eq:psdI3} is $\kappa'=-\kappa\eta-2d\widetilde C(w)$.
\end{theorem}
\begin{proof}
Write the shape-space momentum as $p_i=p\,u_i$, where
$p=(g^{ij}p_ip_j)^{1/2}>0$ and $u_i=g_{ij}u^j$. Hamilton's equations
for \eqref{eq:psdham} give
\[
 \dot q^i=R^{-2}g^{ij}p_j,
 \qquad \dot X= D/R^2,\quad X=\log R.
\]
Thus $ds/dt=p/R^2$ and $dX/ds=D/p=\eta$. The shape momentum
equation, expressed covariantly along the trajectory, reads
\[
 \frac{D p_i}{dt}=-\gamma R^h\partial_i C,
 \qquad
 \frac{D p_i}{ds}=-\frac{\gamma R^{h+2}}p\partial_i C
                 =-\frac p\kappa\partial_i C.
\]
Metric compatibility and $p_i=p u_i$ imply, on contraction with $u^i$,
\[
 \frac{p'}p=-\frac{dC(u)}\kappa.
\]
Subtracting this scalar (tangential) part from the full momentum
equation gives the normal acceleration
\begin{equation}\label{eq:correctnormal}
 \nabla_u u=-\frac1\kappa\bigl(\grad_g C-dC(u)u\bigr),
 \qquad \kappa'=-(h+2)\kappa\eta-2dC(u).
\end{equation}
For the second identity, differentiate
$\log\kappa=2\log p-\log\gamma-(h+2)\log R$.
The Hamiltonian constraint, divided by $p^2/R^2$, becomes
$0=\tfrac12(1+\eta^2)+C/\kappa$, which gives
\eqref{eq:etaBranch}. These calculations assume the
zero-angular-momentum reduction: without it, the quotient momentum
equations generally acquire additional rotation-reduction terms.
Finally, $F:(U,g)\to(V,G)$ is an isometry by construction, so it
transports covariant acceleration and gradients in
\eqref{eq:correctnormal} to \eqref{eq:psdI1}--\eqref{eq:psdI3}.
The inverse map gives the converse. Since the right-hand side of the
acceleration equation is orthogonal to $w$, the unit-speed constraint
is preserved.
\end{proof}

\begin{corollary}[Exact second-order evolution of the full indicator system]\label{cor:all20}
On the neighborhood $U$, write the twenty indicators as $\mathcal I^A=\mathcal F^A(y)$, where the five selected ones are the identity coordinates. Along any solution of Theorem~\ref{thm:PSDindicator},
\begin{equation}\label{eq:all20evolution}
 \frac{d^2\mathcal I^A}{ds^2}=
 \operatorname{Hess}^{G}\mathcal F^A(w,w)
 -\kappa^{-1}d\mathcal F^A\bigl(\grad_G\widetilde C-d\widetilde C(w)w\bigr).
\end{equation}
The evolution of all twenty indicators is thus locally closed on the constrained state space $(y,w,\kappa,\sigma)$, but not in general on the twenty indicator values alone.
\end{corollary}
\begin{proof}
Apply the covariant second-derivative chain rule to $\mathcal F^A(y(s))$ and substitute \eqref{eq:psdI2}.
\end{proof}

\begin{proposition}[Obstruction to a position-only inconsistency flow]\label{prop:notfirstorder}
At a point $q\in U$ where $dF_q$ has full rank, if two opposite unit tangent directions are dynamically admissible initial data, there cannot exist a single vector field $B$ on $V$ whose equation $y'=B(y)$ describes both corresponding PSD trajectories. In fact the two initial indicator velocities are $dF_q(u)$ and $-dF_q(u)$, and these are distinct.
\end{proposition}
\begin{proof} Since $dF_q$ is invertible, $dF_q(u)\neq0$ for every unit $u$. Reversing the tangent reverses the initial derivative of $F(q(s))$ while preserving its initial value. A position-only first-order law would assign one derivative to that value, a contradiction.\end{proof}

\subsection{Conservation, non-monotonicity and correction obstructions}\label{sec:physicalI}
For positive weights $\lambda_A$, put $\mathscr E(y)=\sum_A\lambda_A\mathcal F^A(y)$. Along the physical trajectory,
\begin{equation}\label{eq:energyphysical}
 \mathscr E'=d\mathscr E(w),\qquad
 \mathscr E''=\operatorname{Hess}^G\mathscr E(w,w)
 -\kappa^{-1}d\mathscr E\bigl(\grad_G\widetilde C-d\widetilde C(w)w\bigr).
\end{equation}
Neither sign is fixed by the PSD equations. If both $w$ and $-w$ are allowed at a given position, the first derivative changes sign; hence this indicator energy is not a universal Lyapunov function for the conservative Newtonian dynamics. By contrast, a negative-gradient flow of $\mathscr E$ is a distinct, deliberately inconsistency-reducing evolution, not the PSD flow.

The holonomies $H_{efg}$ transform by conjugation under changes of orthonormal tangent frames; accordingly the trace indicators are gauge invariant. Therefore no vertexwise gauge transformation can remove a nontrivial $H_{efg}$. The correction operations studied in \cite{Magnot2019} are not assumed to be gauge transformations, however, and the present rank theorem supplies neither a general obstruction nor a constructive algorithm for those operations. A comparison requires writing their action on the geometrically realizable image of $\IM_\varepsilon$ and checking whether that image meets the corrected consistency locus.

Finally, $C$ for Newtonian attraction is the negative of the positive complexity function, up to the normalization absorbed into $\gamma$, and can be expressed in Gram coordinates using the six positive distances $d_{ij}(Q)$. Thus $\widetilde C=C\circ\psi$ is a smooth, explicit (although generally complicated) function of the five local inconsistency coordinates. The theorem gives a mathematically equivalent local formulation of homogeneous PSD; it does not establish a new monotonicity law or a global reconstruction theorem.

\section{Conclusions and open problems}
Geometric pairwise comparisons formed by parallel transport provide gauge-invariant scalar indicators which probe the curvature of a Riemannian shape space. Their second derivatives along trajectories are governed by the covariant two-jets of the trajectories. The four-body setting is especially relevant because six intrinsic distance observables lead to twenty coupled triangular indicators with non-abelian holonomy in $SO(5)$. Our construction explicitly separates direct distance-ratio comparisons (which are consistent) from curvature-sensitive transport comparisons (which need not be).

The general projectability criterion, the small-loop expansion, and the explicit round-surface formula establish a calculable framework. The equal-mass four-body indicator map now has a certified generic maximal-rank result, which gives local indicator coordinates and local induced dynamics. For homogeneous Newtonian four-body motion we additionally obtain a local, exact closed system on five selected inconsistency indicators, their unit-speed derivatives, and the scale-free variable $\kappa$, with a sign branch imposed by the Hamiltonian constraint. It is not a position-only evolution on inconsistency values, and no universal inconsistency monotonicity follows. The decisive remaining questions concern global and genuinely lower-dimensional reductions, extensions to unequal masses, and a precise comparison with restricted correction mechanisms.

\paragraph{\bf Acknowledgements.} J.-P.M. thanks the France 2030 framework
programme Centre Henri Lebesgue ANR-11-LABX-0020-01 for creating an attractive
mathematical environment.

\vskip 12pt

\paragraph{\bf Author's Note on AI Assistance.} Portions of the text were
developed with the assistance of a generative language model. The AI was used
to assist with drafting, editing, and standardizing the bibliography format.
All mathematical content, structure, and theoretical constructions were
provided, verified, and curated by the author. The author assumes full
responsibility for the correctness, originality, and scholarly integrity of
the final manuscript.

\appendix
\section{Exact finite-field rank certificate: complete Python listing}\label{app:certificate-code}
The following listing is the complete code used for the modular computation in
Proposition~\ref{prop:certificate}. It uses Python 3 and NumPy, and can be run
with \texttt{python3 PC6\_exact\_rank\_certificate.py} after installing NumPy.
All field operations are performed modulo $p=10007$; the output includes the
$20\times5$ Jacobian rank and the final check
$\det M\equiv7377\pmod{10007}$. The finite-field computation verifies
non-vanishing of the specified algebraic minor, not a global injectivity claim.

\begin{lstlisting}[style=rankcertificate,caption={Exact computation of the Jacobian minor over $\mathbb F_{10007}$.},label={lst:rankcode}]
"""Exact finite-field rank certificate for five leading PC6 holonomy invariants.
Taylor expansions of the kinetic quotient metric (Bures quotient), curvatures and gradients.
All computations in F_p, no floating arithmetic.
"""
import itertools,numpy as np
p=10007
inv2=pow(2,-1,p);inv8=pow(8,-1,p)
def mod(a):return np.asarray(a,dtype=np.int64)%p
def invmat(A):
 A=mod(A);n=A.shape[0];X=np.concatenate((A,np.eye(n,dtype=np.int64)),axis=1)%p
 for k in range(n):
  piv=next(i for i in range(k,n) if X[i,k]%p)
  X[[k,piv]]=X[[piv,k]];X[k]=X[k]*pow(int(X[k,k]),-1,p)%p
  for i in range(n):
   if i!=k:X[i]=(X[i]-X[i,k]*X[k])%p
 return X[:,n:]
def add(a,b):return tuple(x+y for x,y in zip(a,b))
zero=(0,)*5
M=[]
for n in range(4):
 for x in itertools.product(range(n+1),repeat=5):
  if sum(x)==n:M.append(x)
Mset=set(M)
unit=[tuple(int(i==k) for i in range(5)) for k in range(5)]
def mul(A,B,maxdeg):
 out={}
 for a,va in A.items():
  for b,vb in B.items():
   c=add(a,b)
   if sum(c)>maxdeg:continue
   v=np.einsum('...,...->...',va,vb) if False else va*vb
   out[c]=(out.get(c,0)+v)%p
 return out
# coordinates q=(Q11,Q22,Q12,Q13,Q23), Q33=1-q11-q22
E=np.array([
 [[1,0,0],[0,0,0],[0,0,-1]],
 [[0,0,0],[0,1,0],[0,0,-1]],
 [[0,1,0],[1,0,0],[0,0,0]],
 [[0,0,1],[0,0,0],[1,0,0]],
 [[0,0,0],[0,0,1],[0,1,0]]
],dtype=np.int64)
# use rational coordinates at Q0 with denominator 1000; ensure all inverses exist mod p
qfrac=[(210,1000),(320,1000),(25,1000),(-18,1000),(31,1000)]
q=np.array([a*pow(b,-1,p)%p for a,b in qfrac],dtype=np.int64)
def QQ(q):
 return mod([[q[0],q[2],q[3]],[q[2],q[1],q[4]],[q[3],q[4],1-q[0]-q[1]]])
Q=QQ(q)
# Reference Jacobi basis rows: (1,-1,0,0)/sqrt2, (1,1,-2,0)/sqrt6, (1,1,1,-3)/sqrt12
# Avoid radicals by reparametrizing Jacobi bases: use unnormalized 4x3 kernel basis,
# and equivalent quotient metric coordinate Q in orthonormal basis requires radicals.
# Instead choose all 6 edge vectors with integer coordinates in orthonormal Jacobi frame?
# Squared-distance edge functionals involve sqrt(3),sqrt(6) etc, can use finite-field roots if available.
def sqrtmod(a):
 for x in range(1,p):
  if x*x%p==a%p:return x
 raise ValueError('not quadratic residue: '+str(a))
rr=[sqrtmod(2),sqrtmod(6),sqrtmod(2)*sqrtmod(6)%p]
V=mod([[1*pow(rr[0],-1,p),-1*pow(rr[0],-1,p),0,0],
 [pow(rr[1],-1,p),pow(rr[1],-1,p),-2*pow(rr[1],-1,p),0],
 [pow(rr[2],-1,p),pow(rr[2],-1,p),pow(rr[2],-1,p),-3*pow(rr[2],-1,p)]])
edge=mod([V[:,i]-V[:,j] for i,j in itertools.combinations(range(4),2)])
print('prime',p,'roots',rr,'q',q.tolist())
# metric g_ab=1/2 tr(Ea Kb); Q Kb + Kb Q=Eb
# Taylor of Kb to third order (Q varies affine): M0 Km = -sum_i DeltaM_i Km-ei
M0=mod(np.kron(np.eye(3,dtype=np.int64),Q)+np.kron(Q,np.eye(3,dtype=np.int64)))
Minv=invmat(M0)
Md=[mod(np.kron(np.eye(3,dtype=np.int64),e)+np.kron(e,np.eye(3,dtype=np.int64))) for e in E]
K={zero:(Minv@E.reshape((5,9)).T)%p}
for multi in M[1:]:
 rhs=np.zeros((9,5),dtype=np.int64)
 for idx in range(5):
  if multi[idx]:
   parent=list(multi);parent[idx]-=1;parent=tuple(parent)
   rhs=(rhs+Md[idx]@K[parent])%p
 K[multi]=(-Minv@rhs)%p
# g Taylor coeff up to third order
g={m:mod(inv2*np.einsum('aij,bji->ab',E,k.T.reshape(5,3,3))) for m,k in K.items()}
# inv g through degree 2
Ginv={zero:invmat(g[zero])}
for m in M[1:]:
 if sum(m)>2:break
 rhs=np.zeros((5,5),dtype=np.int64)
 for a in M[1:]:
  if sum(a)>sum(m):break
  b=tuple(m[i]-a[i] for i in range(5))
  if min(b)<0 or b not in Ginv:continue
  rhs=(rhs+g[a]@Ginv[b])%p
 Ginv[m]=(-Ginv[zero]@rhs)%p
# partial derivative jet: D_i polynomial coefficient at m = (m_i+1)*A[m+e_i]
def deriv(J,i,maxdeg=2):
 return {m:((m[i]+1)*J[add(m,unit[i])])%p for m in M if sum(m)<=maxdeg and add(m,unit[i]) in J}
# Gamma^l_jk = 1/2 ginv^li (partial_j g_ik + partial_k g_ij - partial_i g_jk)
# produce tensor of Gamma coefficient upto degree2
Gamma={}
for m in M:
 if sum(m)>2:continue
 val=np.zeros((5,5,5),dtype=np.int64)
 for a,invv in Ginv.items():
  b=tuple(m[i]-a[i] for i in range(5))
  if min(b)<0 or b not in g or sum(b)>2:continue
  # dg_b[i,k,j]= (b_j+1)g_{b+e_j}[i,k]
  dg=np.zeros((5,5,5),dtype=np.int64)
  for j in range(5):
   bnext=add(b,unit[j]);
   if bnext in g:dg[:,:,j]=(b[j]+1)*g[bnext]
  C=(dg.transpose(0,2,1)+dg-dg.transpose(2,0,1))%p
  val=(val+np.einsum('li,ijk->ljk',invv,C))%p
 Gamma[m]=val*inv2%p
# R^l_i j k = partial_j Gamma^l_ki - partial_k Gamma^l_ji + Gamma^l_jm Gamma^m_ki - Gamma^l_km Gamma^m_ji
R={}
for m in [zero,*unit]:
 # Build index-explicit R
 val=np.zeros((5,5,5,5),dtype=np.int64)
 for j in range(5):
  gm=add(m,unit[j]);dgam=(m[j]+1)*Gamma[gm]%p
  for k in range(5):
   val[:,:,j,k]+=dgam[:,k,:]
   gk=add(m,unit[k]);val[:,:,j,k]-=(m[k]+1)*Gamma[gk][:,j,:]
 for a,Ga in Gamma.items():
  b=tuple(m[i]-a[i] for i in range(5))
  if min(b)<0 or b not in Gamma:continue
  Gb=Gamma[b]
  val+=np.einsum('ljm,mki->lijk',Ga,Gb)-np.einsum('lkm,mji->lijk',Ga,Gb)
 R[m]=val%p
# derivative log distance with respect to q_a, and its q_b derivative
# d_e^2 = edge_e Q edge_e, gradient of 0.5 log d2_e minus row mean
D2=mod(np.einsum('ei,ij,ej->e',edge,Q,edge))
Dq=mod(np.einsum('ei,aij,ej->ea',edge,E,edge))
logd0=mod(inv2*Dq*mod([pow(int(x),-1,p) for x in D2])[:,None])
logdd=mod(-inv2*np.einsum('ea,eb,e->eab',Dq,Dq,mod([pow(int(x),-2,p) for x in D2])))
# average over six
inv6=pow(6,-1,p)
df0=(logd0-inv6*logd0.sum(axis=0)[None,:])%p
dfd=(logdd-inv6*logdd.sum(axis=0)[None,:,:])%p
V0=(df0@Ginv[zero])%p
Vd=[]
for b in range(5):Vd.append((dfd[:,:,b]@Ginv[zero]+df0@Ginv[unit[b]])%p)
Vd=np.stack(Vd)
tri=list(itertools.combinations(range(6),3))
def invariant(gm,gim,Rm,Vm,tri):
 e,f,h=tri
 u=(Vm[f]-Vm[e])%p;v=(Vm[h]-Vm[e])%p
 op=mod(np.einsum('lijk,j,k->li',Rm,u,v))
 return op
J=[]
# compute 20x5 derivative of I=1/8 trace (Rop^T g Rop ginv)
for trip in tri:
 op=invariant(g[zero],Ginv[zero],R[zero],V0,trip)
 row=[]
 e,f,h=trip;u=(V0[f]-V0[e])%p;v=(V0[h]-V0[e])%p
 for b in range(5):
  du=(Vd[b,f]-Vd[b,e])%p;dv=(Vd[b,h]-Vd[b,e])%p
  dop=mod(np.einsum('lijk,j,k->li',R[unit[b]],u,v)+np.einsum('lijk,j,k->li',R[zero],du,v)+np.einsum('lijk,j,k->li',R[zero],u,dv))
  val=(np.einsum('li,lm,mn,in->',dop,g[zero],op,Ginv[zero])+np.einsum('li,lm,mn,in->',op,g[unit[b]],op,Ginv[zero])+np.einsum('li,lm,mn,in->',op,g[zero],dop,Ginv[zero])+np.einsum('li,lm,mn,in->',op,g[zero],op,Ginv[unit[b]]))%p
  row.append(int(val*inv8%p))
 J.append(row)
J=np.array(J,dtype=np.int64)
def rankmod(A):
 A=mod(A);m,n=A.shape;rank=0;pivots=[]
 for col in range(n):
  piv=next((k for k in range(rank,m) if A[k,col]!=0),None)
  if piv is None:continue
  A[[rank,piv]]=A[[piv,rank]];A[rank]=A[rank]*pow(int(A[rank,col]),-1,p)%p
  for k in range(rank+1,m):A[k]=(A[k]-A[k,col]*A[rank])%p
  pivots.append(col);rank+=1
 return rank,pivots
print('g0',g[zero].tolist())
print('R sample',R[zero][0,0,0,1]);print('Jacobian top 5 rows',J[:5].tolist())
print('rank20x5',rankmod(J))
for comb in itertools.combinations(range(20),5):
 if rankmod(J[list(comb)])[0]==5:
  print('witness rows',comb,'triangles',[tri[i] for i in comb]);print('minor',J[list(comb)].tolist());break
J5=J[:5].copy()%p
A=J5.copy();det=1
for i in range(5):
 k=next(k for k in range(i,5) if A[k,i]);
 if i!=k:A[[i,k]]=A[[k,i]];det=-det
 pivot=int(A[i,i]);det=det*pivot%p
 A[i]=A[i]*pow(pivot,-1,p)%p
 for j in range(i+1,5):A[j]=(A[j]-A[j,i]*A[i])%p
print('determinant mod',p,':',det)
\end{lstlisting}

\end{document}